\documentclass[aps,amsmath,amssymb,reprint,onecolumn,longbibliography]{revtex4-1}

\usepackage{graphicx}
\usepackage{amsmath,amssymb}
\usepackage{textcomp}
\usepackage{hyperref}
\usepackage{xcolor}
\usepackage{bm}% bold math

\newcommand{\dd}{\ensuremath{\mathrm{d}}}

\newcommand{\vns}{\ensuremath{v_\mathrm{ns}}}

\newcommand{\bv}[1]{\ensuremath{\mathbf{#1}}}

\newcommand{\tauek}{\ensuremath{\tau_\mathrm{Ekman}^\mathrm{eff}}}
\newcommand{\nueff}{\ensuremath{\nu_\mathrm{eff}}}
\newcommand{\rhos}{\ensuremath{\rho_\mathrm{s}}}

\begin{document}

\title{Rotating Spherical Thermal Counterflow of He II in Open Geometry}

\author{N. Mondal}
\author{J. Mackovčák}
\author{F. Novotný }\email {Present address: Low Temperature Laboratory, Department of Applied Physics, Aalto University, Espoo, Finland.}
\author{L. Skrbek}\email{ladislav.skrbek@matfyz.cuni.cz}
\author{B. Szalai}
\author{M. Talíř }
\affiliation{Faculty of Mathematics and Physics, Charles University, Ke Karlovu 3, Prague, 121 16, Czech Republic}
\author{M. Kohout}
\affiliation{Institute of Physics of the Czech Academy of Sciences, Na Slovance 2, Prague 182 00, Czech Republic}
\author{E. Varga}\email{emil.varga@matfyz.cuni.cz}
\affiliation{Faculty of Mathematics and Physics, Charles University, Ke Karlovu 3, Prague, 121 16, Czech Republic}

\date{\today}

\begin{abstract}
We report experimental results on stationary and rotating spherical counterflow in superfluid $^4$He (He II) in an open geometry. We measure the vortex line density using second sound attenuation simultaneously by two pairs of sensors oriented in perpendicular and parallel directions with respect to the rotation axis. In spherically symmetric counterflow, both with and without rotation, the vortex line density increases with power applied to the central heater. At sufficiently high counterflow velocities $v_{ns}$ we find a power law dependence $L(v_{ns}, \Omega) - L_0 \propto (v_{ns} - v_c)^\alpha$, where $v_c$ is a temperature-dependent critical velocity and $L_0$ is a subcritical vortex line density. The critical velocities $v_c$ fall rapidly with increasing temperature, in contrast to nearly temperature-independent critical velocity for linear counterflow or superflow, however, qualitatively similar to the first critical velocity (the TI turbulent state) in narrow circular tubes and high aspect ratio rectangular channels. The power law exponent $\alpha = 1.3\pm 0.2$, weakly increasing with temperature, is closer to the quasi-classical $L \propto v_{ns}^{3/2}$ than to the rectilinear counterflow $L \propto v_{ns}^2$. Additionally, we present evidence for long-range vortex pinning between 10~cm distant walls. Second sound attenuation is found to be dependent on the rotational history of the system: history of rotation induces hysteretic behavior of the observed vortex line density with $v_{ns}$. We find metastable deviation from the equilibrium vortex line density in steady rotation upon slow deceleration of the system. In particular, on the deceleration of the angular velocity below about 20-30 deg/s the measured vortex line density increases, suggesting that instead of vortices leaving the sample the oppositely oriented quantum vortices enter in order to mimic solid body rotation.
 
\end{abstract}

\maketitle
\section{Introduction}
Rotating thermally driven turbulent flows occurring in Nature on geophysical or astrophysical scales as well as on industrial and laboratory scales due to mankind activity, some of them affecting our everyday life, are subject of intense studies. A large part of these
flows, such as  convective flows on the surfaces and in the interiors of the Earth \cite{WeMcPh}, planets \cite{TerWeather,TerWeather1} or stars \cite{SreeniSchu}, flows in the vicinity of black holes \cite{BlackHole,BlackHole1} or hydrodynamics of explosions \cite{explosion} are characterized by a spherical symmetry. Thermally driven large scale flows of classical viscous fluids are often modeled via Rayleigh-B\'{e}nard convection, studied in the laboratory utilizing the suitable properties of cryogenic helium gas \cite{Magic,SciRep,Niemela2000} as a working fluid. Additionally, a much wider range of fundamentally important, thermally driven flows such as in the interior of rotating neutron stars -- pulsars \cite{NeutronStar} becomes experimentally accessible using the superfluid $^4$He (He II) \cite{TT,SB,Antonopoulou_2022} and $^3$He phases \cite{Autti-Graber-Haskell}, via suitably constructed analogies \cite{Volovik,Graber-Andersson-Hogg}.

To this end, thermal counterflow of superfluid $^4$He (He II) is unique in that it transports heat convectively, however, with zero net mass flow. Since the pioneering work of Vinen \cite{VinenOld} thermal counterflow in channels of constant cross section has been the most investigated quantum flow. Studied above $\approx 1\,$K, He II displays the two-fluid behavior, as if consisting of two components: the inviscid superfluid component whose flow is potential everywhere except in the cores of quantized vortices and viscous normal component, carrying all the entropy content of He II. Both components can easily become turbulent; one then speaks about dual turbulence possessing complex features \cite{BookQT}, some of them arising due to friction on channel walls. 

Spherically symmetric counterflow so far has attracted only limited attention from the theoretical/numerical as well as experimental side. Lacking the channel walls, in open geometry it represents an unbounded flow. Theoretical and numerical studies of spherical counterflow by Varga \cite{VargaSpherical} and by Inui \& Tsubota \cite{InuiTsubota}, as well as 2D studies of cylindrically symmetric flows by Sergeev \& Barenghi \cite{SergeevBarenghi} suggested that a radial temperature gradient must exist in order for a stable steady-state counterflow to form. This theoretical prediction was confirmed in open He II bath by direct measurement of He II temperature using small sensors approaching a spherical millimeter-size heater \cite{Xie}. Stationary spherical counterflow has then been experimentally investigated in Prague by second sound attenuation detecting the presence of vortex lines; first in a brass spherical cell 20~mm in diameter using a pair of circular second sound sensors placed at the poles \cite{BrassSpherical} and then in a large volume open He~II bath \cite{JLTPsphericalOpen}, where a monotonic increase of vortex line density with counterflow velocity was observed, at variance with previous experiments in a closed cell \cite{BrassSpherical} prone to overheating. Additionally, a rapid transition dynamics (turbulence buildup and decay occurring on timescale comparable with the decay of small vortex loops) was observed, without the hallmark power-law scaling of the decay.

This work extends our previous study \cite{JLTPsphericalOpen} of the steady-state spherical counterflow in open geometry. Here, we combined the spherical counterflow with rotation around the vertical axis and measure the vortex line density simultaneously by two pairs of second sound transducers in both horizontal and vertical directions. Rotation, typically, drastically modifies classical as well as quantum flows. A prime example is the rotating bucket of He~II \cite{Osborne,Gibert}, where the hexagonal array of rectilinear vortex lines at length scales larger than the intervortex distance (often called quantum length scale) mimics solid body rotation. Under steady rotation the vortex line density (total length of vortices per unit volume or, equivalently, the number of rectilinear vortices per unit area) is usually (but see later) found to obey the Feynman rule \cite{Feynman}: $L_{\rm F}=2 \Omega/\kappa$, where $\Omega$ is the angular velocity of rotation and $\kappa=2\pi\hbar/m_4$ denotes the unit of circulation, where $\hbar$ is the reduced Planck constant and $m_4$ is the mass of $^4$He atom. The vortex lattice can become unstable due to  Donnelly-Glaberson instability \cite{DG1,DG2} -- which leads to the excitation of helical Kelvin waves  with the dispersion relation $\omega = 2\Omega + \beta k^2$, where $\beta = \kappa/4\pi \ln\left(b/\xi\right)$ and the wave-vector $\bv k$ is assumed to be oriented parallel to the axis of rotation; $b$ is the typical distance between quantized vortices and $\xi$ denotes the vortex core parameter \cite{BookQT}. 

This paper is organized as follows: The experimental setup is described in Sec. II, experimental results on vortex line density in stationary and rotating spherical counterflow and long-range vortex pinning in spindown are presented and discussed in Sections III and IV, after which conclusions and  future perspectives follow.

\section{Experimental setup}
 
\begin{figure}
    \includegraphics[width=0.9\linewidth]{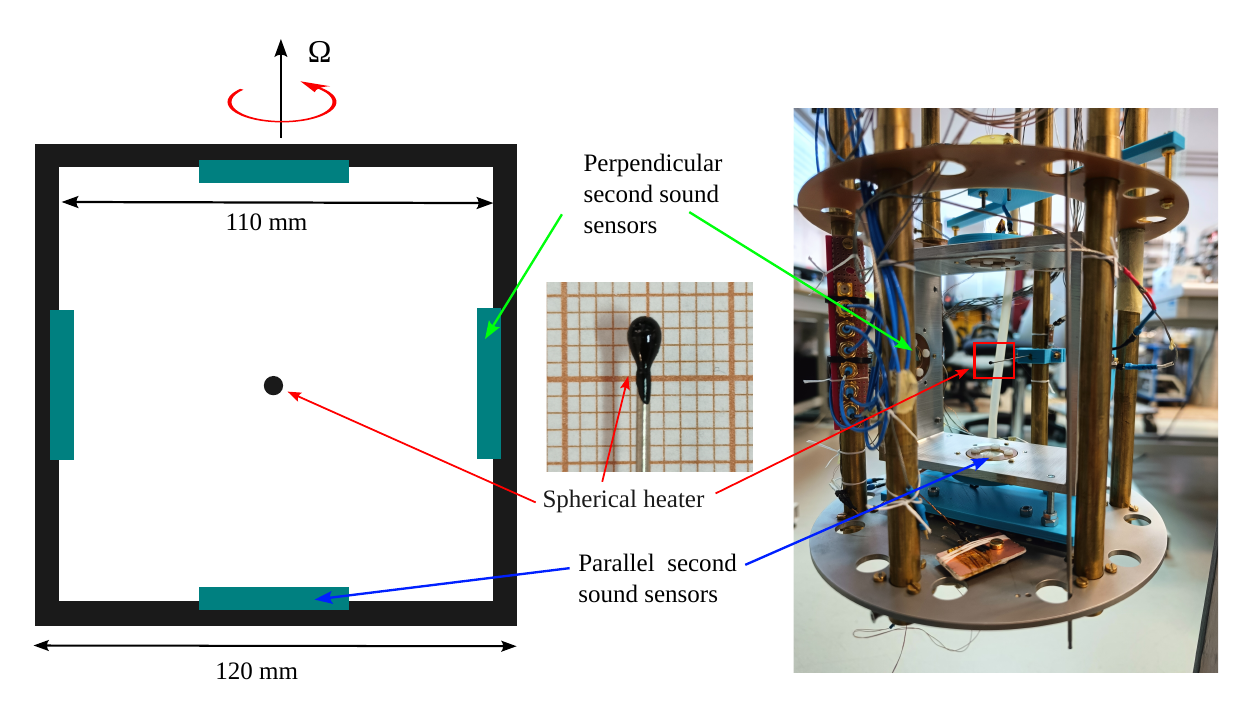}
    \caption{Schematic of the experimental setup showing the spherical heater in its geometrical center, the geometry of two pairs of second sound sensors and photographs of the cryogenic parts of the experiment in the open helium bath 200 mm in diameter.}
    \label{fig:setup}
\end{figure}

\begin{figure}
    \centering
    \includegraphics[height=0.27\linewidth]{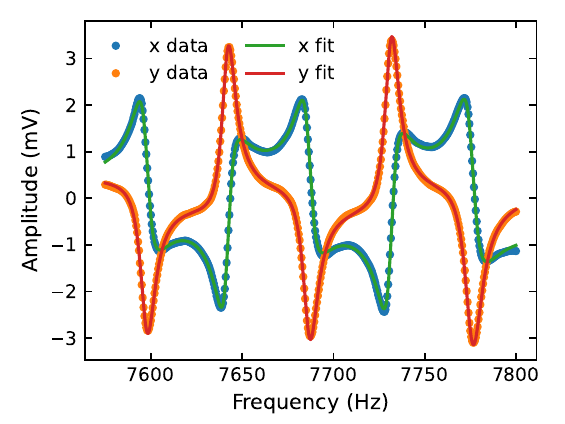}%
    \includegraphics[height=0.27\linewidth]{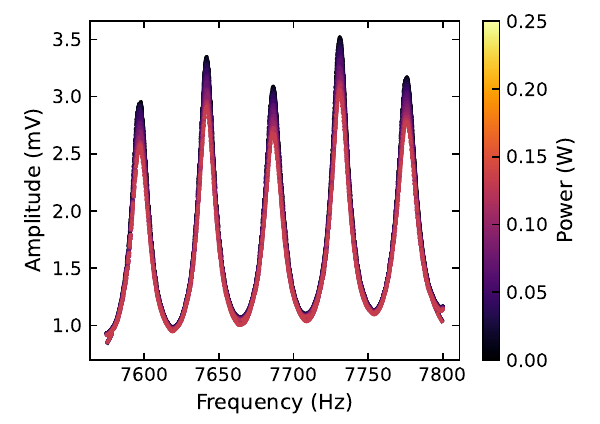}%
    \includegraphics[height=0.27\linewidth]{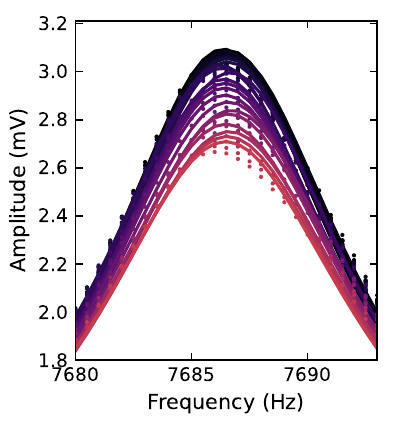}%
    
    \caption{Left: The part of the second-sound spectrum (the in-phase, $x$, and quadrature, $y$, outputs of the lock-in amplifier) containing five resonances measured using the second-sound sensor pair oriented perpendicular to the axis of rotation at $1.45\,\mathrm{K}$ and a rotation speed of $30\,$deg/s (circles) and the corresponding fit based on five equally spaced Lorentzians and linear background (solid lines). Middle: Example of attenuation of the amplitude of the same second sound spectrum  $a=\sqrt{(x^2+y^2)}$ with increasing heater power. Right: The close-up of the vicinity of the top of the individual second sound peak illustrating the dependence of attenuation with applied power to the central heater.  }
    \label{fig:spectrum}
\end{figure}

The experiment is performed on a custom-made rotating platform (for a detailed description and photograph, see Ref.  \cite{4thSound,Dwivedi}) that supports an open bath experimental cryostat as well as all necessary electronic equipment. The second sound experimental setup for this measurement is illustrated in Fig.~\ref{fig:setup}. It consists of two pairs of second-sound sensors 110 mm apart. Oscillating 30 \textmu m thick membranes with pores approximately 100 nm in size act both as the second-sound generators and sensors \cite{Varga2019}. Each pair of sensors acts as an acoustic resonator for the second sound. Second sound attenuation is measured in both horizontal ({\bf {k}}$_{\rm{ss}} \perp {\mathbf {\Omega}}$,  Au-sputtered sensors) and vertical ({\bf {k}}$_{ss} \parallel {\mathbf {\Omega}}$  Al-sputtered sensors) directions, where {\bf {k}}$_{\rm{ss}}$ is the wave vector of second sound.  The change in the attenuation of the resonance (which depends on  the angle $\theta$ between the vortex and direction of sound propagation as $\sin^2\theta$, i.e., second sound is not dissipated when propagating parallel to a straight vortex \cite{Babuin2012}) is used to calculate the vortex line density using
\begin{equation}
    \label{eq:L}
        L =\frac{G\Delta_0}{B\kappa}\left(\frac{a_0}{a}-1\right)\,,
\end{equation}
where $B$ is the dissipational temperature-dependent mutual friction parameter tabulated in Ref.~\cite{DB}, $\Delta_0$ is the width of the unattenuated second sound resonance, and $a_0$, $a$ are the amplitudes on resonance of unattenuated and attenuated second sound peaks, respectively. For a disordered, turbulent tangle, one can assume a random orientation of quantized vortices uniformly distributed in all directions, which results \cite{Babuin2012} in $G=6\pi$. If all vortices are oriented perpendicular to the direction of sound propagation, ${\mathbf k}_{ss}$, then $G=4\pi$  \cite{Babuin2012}, which is appropriate for the case of steady rotation without counterflow. For the turbulent cases we will use $G=6\pi$ in the following, noting that this may overestimate the vortex line density in rotating cases at low heat fluxes. For pure rotation (Sec.~\ref{sec:feynman-pinning}) we use $G=4\pi$, which may underestimate the vortex line density in the turbulent transients.

As the source of the spherical counterflow, we use a $120\,\Omega$ SMD resistor  (Surface Mount Resistor), embedded inside an ellipsoid of diameter $2R_0$ ranging from 2 to 2.5 mm made of Stycast 2850FT (see Fig.~\ref{fig:setup}), which is positioned at the centre of the aluminum frame holding the second sound sensors. This geometry differs from our previous stationary spherical counterflow study \cite{JLTPsphericalOpen} in that the heater is held by a single horizontal support steel tube (through which current leads are routed) attached outside the frame. In our previous study \cite{JLTPsphericalOpen} the heater was supported by oppositely oriented current leads spanning the entire support structure, which could have served as a pinning line for quantized vortices.

Fig.~\ref{fig:spectrum} shows the typical second sound spectrum. Due to large distance between sensors the resonance peaks are rather closely spaced and partly overlap. In order to increase the accuracy, five neighboring second sound resonances are fitted by linear background and five equally spaced Lorentzians simultaneously. The middle panel shows the same frequency range of the second sound spectra measured for different powers of the central heater generating counterflow under rotation of $30$ %^\circ
deg/s. The right panel is a close-up of the vicinity of the individual resonant second sound peak, showing in more detail how the amplitude drops with increasing power applied to the central heater. For applied power up to 0.2~W the resonant frequencies are stable within $\approx 0.1$~Hz for $T \leq 1.65$~K, but the stability decreases to about 1~Hz for $T \geq 1.95$~K. The quality of the measured spectra in parallel and perpendicular direction with respect to the rotation axis is similar.

There is additional complication in applying Eq.~\eqref{eq:L} to calculate vortex line density in spherically symmetric counterflow turbulence. Eq.~\eqref{eq:L} implicitly assumes that vortex line density is homogeneous in the space between second sound sensors. While this assumption is justified for the case of rotating bucket, for the 1D channel counterflow as well as in turbulent coflow, for spherical counterflow, even in the steady-state case,  $L$ depends on the position in the He~II bath. It was previously shown \cite{EmilSimoneLadik} that the second sound attenuation measures the spatial average of vortex line density weighted by the local second sound amplitude (the same holds for any sound with non-zero oscillating $\vns$, e.g., fourth sound \cite{novotnyTurbulentDissipativeCoupling2025}). In the present work, we use second sound resonant modes of frequencies around 14 to 16~kHz, which translates to maximum wavelength $\lambda_\mathrm{max} \approx 1.5$~mm, i.e. the length scale at which the averaging weight oscillates is $\lambda_\mathrm{max}/2 = 0.75$~mm or smaller, which is on the scale of the size of the heater. Moreover, by averaging the attenuation signal from five neighboring modes the vortex line density is sampled at slightly different positions given by the positions of the local maxima in the second sound standing wave. Therefore, the second sound measures the average vortex line density in the second sound beam spanning the sensors.

The active area of the sensors is about 1~cm in diameter, which is likely larger than the size of the vortex tangle (see below), therefore the vortex line density calculated using \eqref{eq:L} is rather the total vortex length rescaled to the mode volume of the resonance.

\section{Vortex line density in stationary and rotating spherical counterflow}
\label{sec:steady-state}

\begin{figure}
    \centering
    \includegraphics[width=\linewidth]{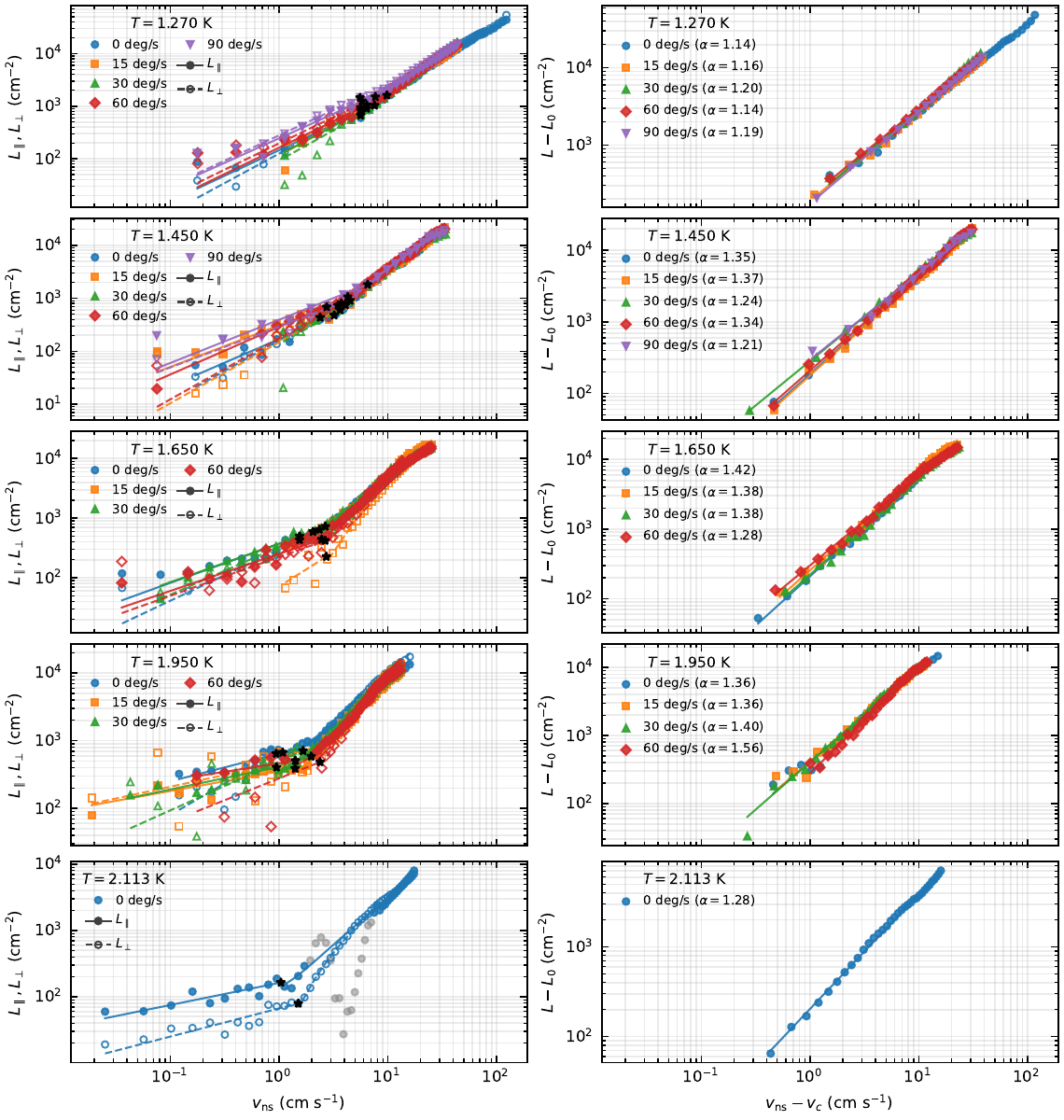}
    \caption{Vortex line density as a function of counterflow velocity for five temperatures spanning 1.27~K to approximately 2.1~K. Left: $L(\vns,\Omega)$ for the second sound direction parallel (filled symbols) and perpendicular (open symbols) to the axis of rotation. The lines indicate fits to a broken power law of the form $L(\vns) = L_0 + a(\vns - v_{\rm c})^\alpha$ for $\vns > v_{\rm c}$ and $L(\vns) = b\vns^\beta$ for $\vns < v_{\rm c}$, with $v_{\rm c}$ indicated by the black stars. At 2.113~K, the gray points were affected by a temperature instability and were omitted from the fitting. Right: Same data in axes shifted by $L_0$ and $v_{\rm c}$ from the power law fits and with $||$ and $\bot$ directions averaged.}
    \label{fig:L-all}
\end{figure}

\begin{figure}
    \centering
    \includegraphics[width=0.95\linewidth]{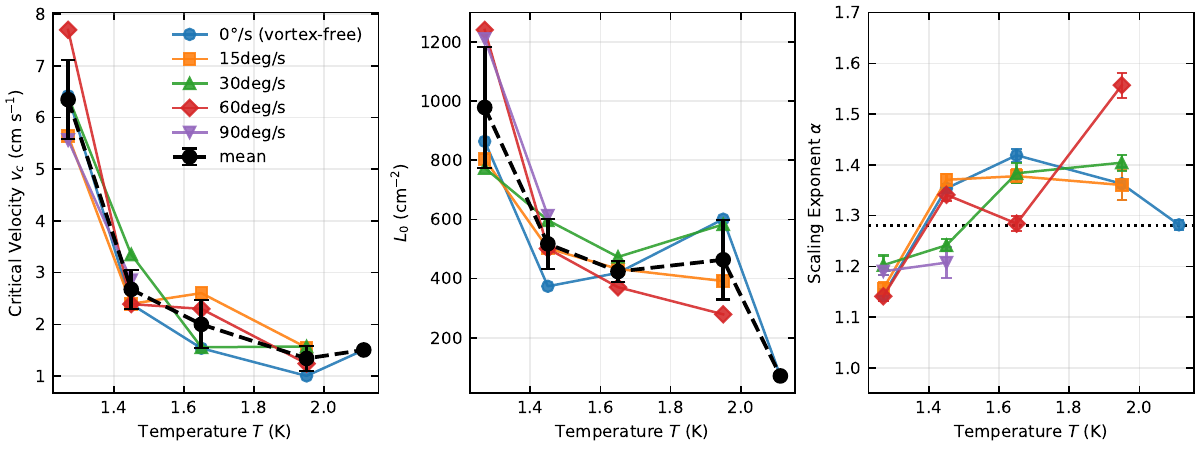}
    \caption{Critical velocities and scaling exponents. (left) The critical counterflow velocity for the onset of the power-law scaling in vortex line density; (middle) The vortex line density $L_0$ at the onset of the power law scaling in Fig.~\ref{fig:L-all}; (right) The power law scaling exponent. A weakly increasing trend of the scaling exponent $\alpha$ with temperature  is observed, but, within scatter, the scaling exponent remains close to about 1.3.
    }
    \label{fig:critical-velocities-exponents}
\end{figure}

We parametrize the steady-state counterflow velocity $\vns$ by the radial counterflow velocity on a $R_0 = 1$~mm shell around an idealized point heat source supplying heat $\dot Q$ as
\begin{equation}
    \label{eq:ss}
    \vns=\frac{1}{4 \pi r^2} \frac{\dot q}{T \sigma \rhos}\,,
\end{equation}
where heat flux $\dot q= \dot Q/(4 \pi R_0^2)$, $\sigma$ is the specific entropy and $\rhos$ is the density of the superfluid component of He~II. The measured vortex line density as a function of $\vns$ is shown in Fig.~\ref{fig:L-all} for all temperatures, angular velocities and second sound directions. We observe a consistent monotonically increasing $L(\vns)$, in line with previous studies in open or semi-open geometries \cite{JLTPsphericalOpen,Kono}, in contrast to the prominent plateau seen in a closed cell \cite{BrassSpherical}, which was likely caused by overheating of the closed cell \cite{JLTPsphericalOpen}.

Within the experimental scatter, the rotation and the direction of second sound propagation have no effect on the observed vortex line density, for angular velocities up to 90~%~$^\circ$
deg/s. Vortex line densities measured without rotation simultaneously in horizontal ($\mathbf{k}_\mathrm{ss} \perp \mathbf{\Omega}$) and vertical ($\mathbf{k}_\mathrm{ss} \parallel \mathbf{\Omega}$) directions are within the experimental uncertainty equal, suggesting that the vortex tangle is spherically symmetric (although a lower symmetry, e.g., an axial toroidal symmetry with respect to the horizontal heater support tube would be sufficient for this observation). This symmetry also appears to be maintained at nonzero angular velocities.

We measured the vortex line density $L(v_{\rm{ns}}, \Omega)$ at various fixed rotation rates with gradually increasing and then decreasing heat flux, in the form of two distinctly separated sections. At low counterflow velocities, the vortex line density is affected by pinning and hysteresis (distinct from the hysteresis discussed below in Sec.~\ref{sec:counterflow-hysteresis}). Therefore, as the reference second sound signal $a_0$ in Eq.~\eqref{eq:L} we always use the maximum amplitude observed in a given section of the experiment, i.e., $L(\vns = 0)\approx 0$. Using a common amplitude $a_0$ for both sections yields a mismatch of the order of $10^2$~cm$^{-2}$ with random sign.

At sufficiently high counterflow velocities we find a power law dependence $L(\vns, \Omega) - L_0 \propto (\vns - v_{\rm c})^\alpha$, where $v_{\rm c}$ is a temperature-dependent critical velocity and $L_0$ is some subcritical vortex line density of similar order, $10^2$~cm$^{-2}$, as the remnant pinned vortices (see Sec.~\ref{sec:pinning} below). We note that some increase in $L$ is also observed for $\vns < v_{\rm c}$, with possibly a less steep power law. The $L(\vns, \Omega)$ data in logarithmic axes are shown in Fig.~\ref{fig:L-all} and the critical velocities $v_{\rm c}$, subcritical vortex line densities $L_0$ and power law exponents $\alpha$ in Fig.~\ref{fig:critical-velocities-exponents}. The critical velocities show a rapid fall with increasing temperature, in contrast to nearly temperature-independent critical velocity for linear counterflow or superflow \cite{Babuin2012}, but, curiously, qualitatively similar to the first critical velocity (the TI turbulent state) in narrow circular tubes and high aspect ratio rectangular channels \cite{tough_rev,PNAStransition}. The power law exponent, shown in Fig.~\ref{fig:critical-velocities-exponents}(right) is for most cases $\alpha = 1.3\pm 0.2$, with weakly increasing trend with temperature. The apparent temperature dependence of the exponent seen in Fig.~\ref{fig:L-all} (left panels), and in Ref.~\cite{JLTPsphericalOpen}, is most likely caused by the temperature-dependent $v_{\rm c}$ and $L_0$.

In all cases, the observed scaling is closer to the quasi-classical relation $L \propto \vns^{3/2}$ \cite{EmilSimoneLadik} rather than to the linear counterflow in channel for which $L \propto \vns^2$ \cite{VinenOld,Babuin2012}. While in 1D channel counterflow $\vns$ is constant, and the turbulence fills the entire channel (nearly \cite{Babuin2012}) uniformly, in open spherical geometry the counterflow velocity decays with radius as $\vns \propto r^{-2}$. The second sound resonator measures the spatially averaged vortex line density $\langle L \rangle= 1/V_\mathrm{ss} \int L(\mathbf{r}) \dd^3 r$ where $V_\mathrm{ss}$ is the volume between the second sound sensors. If local scaling $L(r) \propto \vns^2 \propto r^{-4}$ held everywhere, then the total vortex length inside a sphere of radius $R$ would be $L_\mathrm{tot}=\int_{R_0}^R 4\pi r^2 L(r) \dd r$. The upper integration limit $R$ is given by the distance where the radial counterflow velocity reaches the critical velocity $v_{\rm c}$ as $v_{\rm c} R^2 = \vns  R_0^2$, i.e., $R = R_0 \sqrt{\vns/v_{\rm c}}$, with $\vns$ given by Eq.~\eqref{eq:ss} on the $R_0 = 1$~mm shell. This yields $L_\mathrm{tot} \propto \vns^2 - \sqrt{v_{\rm c}}\vns^{1.5}$ for $\vns > v_{\rm c}$, which asymptotically scales as $\vns^2$, although if the fast converging superflow creates a shell of depleted vorticity close to the heater the exponent could decrease from 2 \cite{JLTPsphericalOpen}.

The more likely scenario, however, is that the horizontal heater supporting tube breaks the spherical symmetry. While the inflowing superfluid remains close to an idealized spherically symmetric sink, the outflowing normal fluid locally injects momentum density in the direction away from the supporting tube at a rate $J = \rho_{\rm n} \pi r_{\rm t}^2 v_{\rm n}(r_0)^2$, where $r_{\rm t} \approx 0.5$~mm is the radius of the support tube and the normal fluid velocity is evaluated on the surface of the heater at $r_0 \approx 1$~mm. Flow resulting from a point source of momentum is described by the Landau-Squire submerged jet \cite{Landau1944,Squire,batchelor_introduction_2000}, which decays at large distances as $v \propto 1/r$, which will be dominant over the $1/r^2$ radial flow. 
The normal fluid Reynolds number (also known as the Donnelly number \cite{Dn}) associated with this flow is $\mathrm{Re}_{\rm n} = r_{\rm p} v_{\rm n} / \nu_{\rm n}$, where $r_{\rm p}$ is the characteristic size of the jet, $\nu_{\rm n} = \eta_{\rm n} / \rho_{\rm n}$ and $\eta_{\rm n}$ is the normal fluid dynamic viscosity tabulated in Ref.~\cite{DB}. For the temperature range considered here, $\nu_{\rm n} \approx 10^{-7}$~m$^2$/s and for $v_{\rm n} \approx 0.1$~m/s we obtain $\mathrm{Re}_{\rm n} \approx 1000$, i.e., a more appropriate description of the normal fluid flow is rather a round turbulent jet. A round jet driven by thermal counterflow was recently studied \cite{PatoRocheMarco} using the second sound attenuation and flow visualization techniques, where a superfluid stagnation point was observed along the jet axis, above which the superfluid is entrained by the normal fluid diverging flow with a  highly inhomogeneous vortex tangle, with cumulative vortex length scaling approximately as heater power to power 3/2. This agrees with the quasi-classical result obtained in coflow where $\alpha=1.5$ is observed \cite{EmilSimoneLadik}, which is obtained based on the analogy with dissipation in classical homogeneous isotropic turbulence (HIT) given by $\varepsilon = \nu \omega^2 = \nueff (\kappa L)^2$, where $\omega$ is the vorticity in classical fluid \cite{Frisch}. In the present case, the scaling exponent is somewhat lower than 1.5, which could be due to the jet pointing away from the sensitive region of the second sound sensing.

\section{Long-range vortex pinning in spindown}
\label{sec:pinning}

While the influence of rotation on the steady-state vortex line density was found to be negligible (which is to be expected, since the counterflow-induced $L \gg 2\Omega/\kappa$), the history of the rotation of the cryostat was found to have two measurable effects: (i) metastable increased second sound attenuation in stationary state, and (ii) increased relaxation time upon changing the counterflow velocity (resulting in hysteretic $L(\vns)$ if $\vns$ is swept at finite rates), which are detailed below.

We attribute these features to vortices pinning across the frame of the experiment (see Fig.~\ref{fig:setup}). While long-term behavior was not studied, stability of the features discussed below was observed on the scale of several hours. This is somewhat surprising, as, using the estimate of Awschalom and Schwarz \cite{Awschalom1984a}, the remnant density $L_R \leq 2 \ln(D/a_0)/D^2 \approx 0.3$~cm$^{-2}$ (or about 20 vortices total in the frame), much smaller than our resolution. However, it should be noted that in Ref.~\cite{Awschalom1984a} the vortices were remnant after a decay of turbulence, and thus had random signs and neighboring vortices could annihilate. The $L_{\rm R}$ estimate follows from bowing of a vortex in the velocity field of its nearest neighbor. Once this bowing exceeds the mean intervortex distance $L_{\rm R}^{-1/2}$, the vortices can reconnect and annihilate. In the present experiment, however, this reconnection cannot lead to annihilation, since all vortices are expected to have the same signs.

\subsection{Metastable second-sound attenuation in stationary state}
\label{sec:feynman-pinning}

\begin{figure}[h]
    \includegraphics[width=0.95\linewidth]{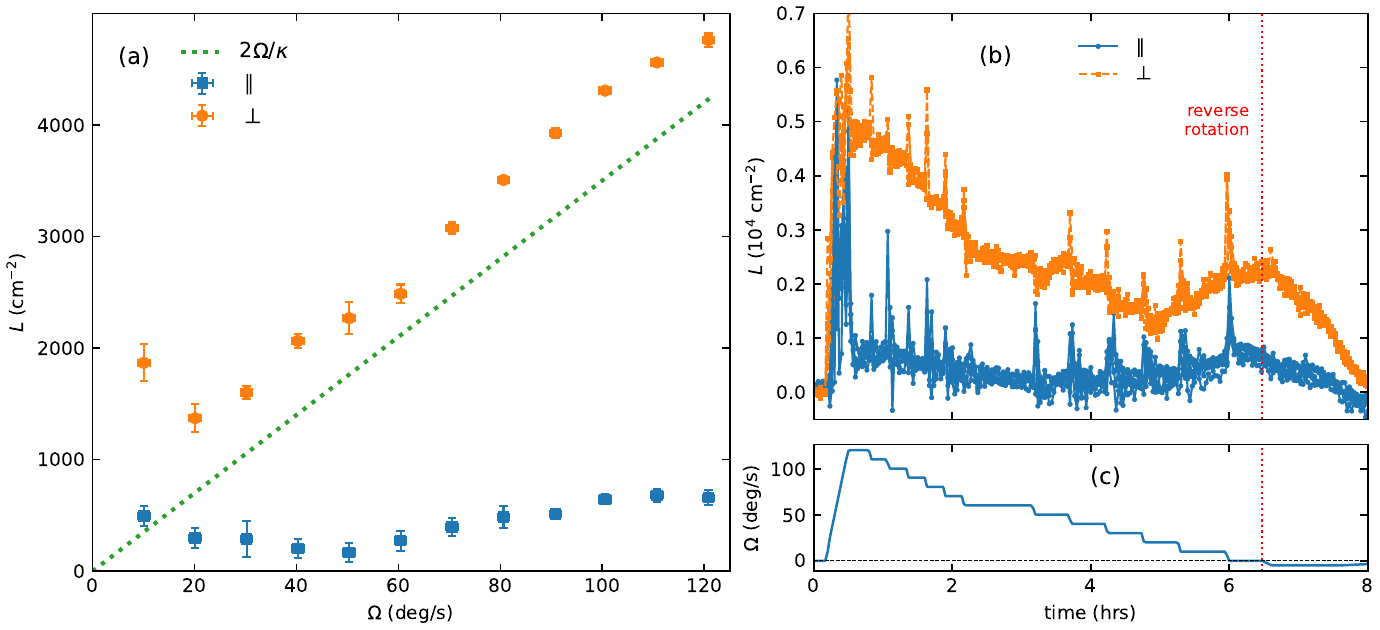}
    \caption{Vortex line density in steady rotation. (a) Vortex line density in the direction parallel and perpendicular to the axis of rotation. The vortex line density is calculated relative to a state before the rotation was first started. The angular velocity of the cryostat was increased from zero to 120~deg/s over about 10~minutes and was then slowly reduced in steps over several hours (panel (c)). (b) Time dependence of the measured vortex line density in the two directions. Every step change in angular velocity induces a turbulent spike in $L$, which also stops decreasing from about 20~deg/s. Reversing the rotation appears to remove the trapped vortices. The data in (a) were calculated as averages at constant $\Omega$, with the initial transients removed.
    }
    \label{fig:stepped-rotation}
\end{figure}

A rotating vessel filled with superfluid helium will create a regular lattice of quantized vortices \cite{Feynman} with density $L_{\rm F} = 2\Omega/\kappa$ (the ``Feynman rule''), which has been confirmed with both direct visualization of the vortex lattice (e.g., \cite{Bewley,Gibert}) and second sound (e.g., \cite{Hall1956,Hall1956a,Swanson,Dwivedi}) in cm-sized vessels of various shapes.
The density $L_{\rm F}$ follows from vorticity of solid-body rotation and should not depend on the geometry. However, attenuation of second sound is proportional to $\mathbf{\Omega} \times (\mathbf{\Omega} \times \mathbf{\tilde v}_\mathrm{ns})$, where $\mathbf{\tilde v}_\mathrm{ns}$ is counterflow velocity in the second sound plane wave parallel to the direction of propagation $\mathbf{k}_\mathrm{ss}$ \cite{Hall1956,Hall1956a}, i.e. the attenuation should be maximal in the direction perpendicular to the rotation axis and zero parallel to it. This is shown in Fig.~\ref{fig:stepped-rotation}a, which plots vortex line density estimated using Eq.~\eqref{eq:L} with $G = 4\pi$ (corresponding to parallel vortices oriented along the rotation axis) measured in stepped spin-down (see time dependence of $\Omega$ in Fig.~\ref{fig:stepped-rotation}c) measured at $T\approx 1.3$~K. For sufficiently high angular velocities, the perpendicular direction shows attenuation consistent with $L_{\rm F}$ and parallel direction remains close to the noise level.

Decreasing the angular velocity below about 50 deg/s, however, we see deviation from the expected trend. The origin of this deviation can be seen in Figs.~\ref{fig:stepped-rotation}b,c, which show the measured $L$ and configured $\Omega$ as a function of time. The sharp spikes in $L$ (lasting several minutes) upon change in $\Omega$ are due to turbulence induced by the rotation change: The Reynolds number associated with the step change in angular velocity $\Delta\Omega\approx 10$~deg/s in a container of diameter $D\approx 20$~cm is $\mathrm{Re}_\mathrm{eff}=\Delta \Omega D^2/\nueff \approx 1.4 \times 10^5$, assuming effective viscosity $\nu_\mathrm{eff}\approx 0.1\kappa$ \cite{babuinEffectiveViscosityQuantum2014,BookQT,Gordeev,Gao,Zmeev}. The decay of the turbulence in the wake of obstacles in the cryostat of typical dimension $a \approx 1$~cm is on the scale of the turnover time $\tau_\mathrm{to} = 2 a / (D |\Delta\Omega|) \approx 2$~s. The present experiment cannot resolve this fast transient, but is consistent with the data in Fig.~\ref{fig:stepped-rotation}b where the spike typically contains a single data point. These single-data point transients were removed from the $\approx 30$~min averaging shown in Fig.~\ref{fig:stepped-rotation}a. 

We note in passing that other potentially relevant timescales are the effective Ekman time $\tauek \approx D/\sqrt{\nu_{\rm{eff}} \Omega} \approx 10-30$~minutes (depending on choice of $\Omega$ in the range of 10 -- 60 deg/s) \cite{NovotnyRot,Greenspan} and the effective viscous diffusion time $\tau_\mathrm{visc}^\mathrm{eff} \approx D^2/\nueff \approx 2$~years, which do not appear to match the transients observed upon changes in angular velocity, therefore we conclude that they are controlled predominantly by the decay of the turbulent wake.

Starting from approximately 40 deg/s, upon each subsequent \emph{decrease} of the angular velocity the steady vortex line density \emph{increased} until completely stopping the rotation, after which the vortex line density was observed to be stable for about 30 min. After this, we rotated the cryostat in the opposite direction to the spindown (marked by the vertical red dotted line), which triggered a slow (approx. 1~hour) relaxation of the vortex line density back to the levels before the experiment began.

This behavior is consistent with strong pinning observed in both $^3$He in aerogel \cite{Autti,Autti-Graber-Haskell} and strongly confined $^4$He \cite{talirDynamicalBackactionNanoscale2026}: as the angular velocity is decreased, the rotation of helium will slowly relax to the new equilibrium. However, in the presence of pinning, the vortices cannot diffuse out of the system and, rather, oppositely-oriented vortices nucleate to reduce the total vorticity. A supporting argument for this scenario is that by reaching zero rotation the detected vortex line density is expected to reach about twice the value which was measured around $\approx 30\,$deg/s, where this behavior onsets. This is in qualitative agreement with the data shown in Fig.~\ref{fig:stepped-rotation}b. Since second sound is not sensitive to the sign of vortices, an increase in attenuation is observed. A possible scenario of the $L$ decrease after the rotation reversal is that the rotation nucleates a sufficient number of oppositely oriented vortices per unit time (trying to reach equilibrium) that annihilation of the original vortices becomes available. We observed nearly identical behavior in planar confined superfluid $^4$He \cite{talirDynamicalBackactionNanoscale2026}.

\subsection{Hysteresis in stationary spherical counterflow}
\label{sec:counterflow-hysteresis}

The steady state data shown in section Sec.~\ref{sec:steady-state} were obtained by sweeping the five resonances and stepping applied power, with power changing typically every 120 s, with the power first increasing and subsequently decreasing in sequence,  either in steady rotation or in a state where the cryostat never rotated after an LHe transfer (i.e., when temperature was increased to 4.2~K).

\begin{figure}[h]
    \centering
    \includegraphics{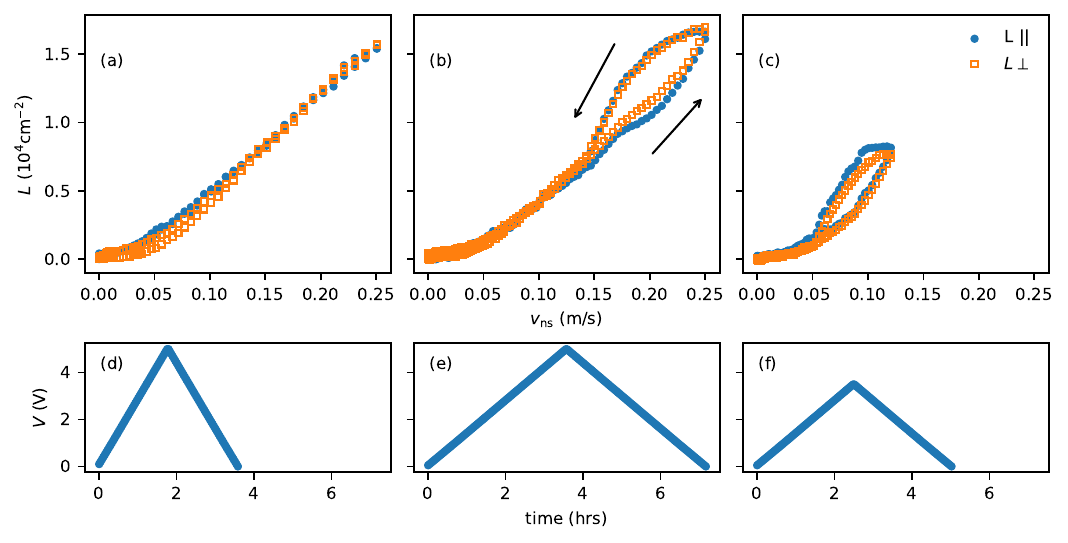}
    \caption{Hysteresis in stationary thermal counterflow. (a -- c) Vortex line density as a function of the counterflow velocity (a) in an annealed state (i.e., the cryostat, after crossing the lambda point, never rotated); (b) after the cryostat rotated at 10 deg/s (rotation was stopped immediately prior to measurement); (c) after a longer rotational sweep (similar to measurement in Fig.~\ref{fig:stepped-rotation}), measured with smaller steps in applied voltage to the counterflow heater and with about 5 hr delay after stopping the rotation prior to the measurement. The arrows in (b) indicate the orientation of the hysteresis loop. Panels (d -- f) show the corresponding voltage applied to the counterflow heater as a function of time.}
    \label{fig:hysteresis}
\end{figure}

If this experimental sequence is repeated when the cryostat had a history of rotation below the $\lambda$-point (but non-rotating \emph{during} the sequence), hysteretic loops open up between the increasing and decreasing sections of the steady state measurement sequence, as can be seen in Figs.~\ref{fig:hysteresis}b,c. This behavior can be reset by simply heating the helium bath above the $\lambda$ point, i.e., even a brief excursion above the superfluid transition temperature is sufficient to close the hysteresis loops, see Fig.~\ref{fig:hysteresis}a. The origin of the hysteresis loop is in increased relaxation time as supported by Fig.~\ref{fig:hysteresis}c, which shows similar data as Fig.~\ref{fig:hysteresis}b measured with slower stepping.

No clear model of the increased relaxation is available currently, but one can speculate that a bundle of like-signed vortices pinned on the central heater and extending across the frame remains in the system after the rotation is stopped. The counterflow generated by the heater will be parallel with these vortices and thus could trigger the Donnelly-Glaberson instability \cite{DG1,DG2}. Sufficiently far from the central heater one could estimate the relaxation rate due to mutual friction, i.e., $\tau_\mathrm{bundle} = 1/(\alpha\kappa L_\mathrm{bundle})$. Taking $L_\mathrm{bundle}$ as the minimum $L$ seen transversely in Fig.~\ref{fig:stepped-rotation} for an order-of-magnitude estimate, $L_\mathrm{bundle} \approx 10^3$~cm$^{-2}$, and $\tau_\mathrm{bundle} \approx 300$~s. However, one should note that the vortex line densities observed in vertical and horizontal directions remain similar, therefore the tangle is unlikely to be significantly elongated along the vertical direction.

\section{Conclusions}

We have performed experiments on stationary and rotating spherical counterflow in superfluid He II in the open geometry. Our main experimental tool was second sound attenuation measured simultaneously by two pairs of sensors oriented in both perpendicular  ($\mathbf{k}_\mathrm{ss} \perp \mathbf{\Omega}$) and parallel ($\mathbf{k}_\mathrm{ss} \parallel \mathbf{\Omega}$) direction of second sound with respect to the rotation axis, yielding average vortex line density $L(v_{\rm{ns}}, \Omega)$ in the space between the sensors. For angular velocities up to 90 deg/s the rotation and the direction of second sound propagation have little effect on the observed vortex line density. Specifically, vortex line density measured without rotation simultaneously in horizontal ($\mathbf{k}_\mathrm{ss} \perp \mathbf{\Omega}$) and vertical ($\mathbf{k}_\mathrm{ss} \parallel \mathbf{\Omega}$) directions are within the experimental uncertainty equal, suggesting that the vortex tangle surrounding the heater is nearly spherically symmetric. This symmetry also appears to be maintained at nonzero angular velocities.

At sufficiently high counterflow velocities $v_{\rm{ns}}$ we find a power law dependence $L(\vns, \Omega) - L_0 \propto (\vns - v_c)^\alpha$, where $v_{\rm c}$ is a temperature-dependent critical velocity and $L_0$ is some subcritical vortex line density of order $10^2$~cm$^{-2}$. We observe some increase in $L$, with possibly a less steep power law also for $\vns < v_{\rm c}$.  The critical velocities $v_{\rm c}$ display a rapid fall with increasing temperature, in contrast to nearly temperature-independent critical velocity for linear counterflow or superflow \cite{Babuin2012}, but, curiously, qualitatively similar to the first critical velocity (the TI turbulent state) in narrow circular tubes and high aspect ratio rectangular channels \cite{tough_rev,PNAStransition}. The power law exponent $\alpha = 1.3\pm 0.2$ generally displays weakly increasing trend with temperature.

Additionally, we present evidence for long-range vortex pinning between $\approx 10$~cm distant walls. Second sound attenuation is found to depend on the rotational history of the system: history of rotation induces hysteretic behavior of the observed vortex line density with counterflow power. We find metastable deviation from the equilibrium vortex line in steady rotation (i.e., from the ``Feynman rule'') upon slow deceleration of the system. In particular, on the deceleration of the angular velocity below about 20-30 deg/s the measured vortex line density increases, suggesting that instead of vortices leaving the sample, oppositely oriented quantum vortices enter in order to mimic solid body rotation.  

We are aware that, due to physical processes of extrinsic vortex nucleation/annihilation of stochastic nature, some of our conclusions are somewhat speculative. Future experiments will be designed with more controlled top and bottom surfaces (i.e., polished surfaces to reduce pinning or grids that provide uniform distribution of similar pinning sites) that should allow a more detailed study of pinning/depinning mechanism of quantum vortices. Moreover, since the presently used second sound sensors are not restricted to work in closed resonant cavities, adding multiple sensors opens up the possibility of tomographic reconstruction of vortex positions (similarly to the ``quasiparticle camera'' used in $^3$He \cite{nobleProducingImagingQuantum2022}). Generally, more effort, both experimental and theoretical/numerical is needed to clarify the underlying physics, relevant to both stationary and rotating spherically symmetric flows of classical viscous fluids as well as superfluids shaping various natural processes.

\section*{Acknowledgements}
 Fruitful discussions with D. Schmoranzer are appreciated. This research was supported by Czech Science Foundation (GACR) under \#25-16588S and 25-16386S.

\bibliography{references}

\end{document}